\pdfoutput=1
\documentclass[10pt,journal]{IEEEtran}
\usepackage{amsmath,amssymb,graphicx,booktabs,balance}
\usepackage{microtype}
\usepackage[hidelinks]{hyperref}
\newcommand{\TC}{\mathrm{TC}}
\newcommand{\NTC}{\mathrm{NTC}}

\newcommand{\Prob}{\mathbb P}
\newcommand{\I}{\mathcal I}
\begin{document}
\title{On the Exact Characterization of Energy Efficiency in Timing-Channel Communications}
\author{Fabio~Busacca,~\IEEEmembership{Member,~IEEE,}
        Laura~Galluccio,~\IEEEmembership{Member,~IEEE,}
        Joannes~Sam~Mertens,
        Giacomo~Morabito,
        and~Sergio~Palazzo,~\IEEEmembership{Member,~IEEE}
\thanks{F. Busacca, L. Galluccio, S. Mertens, and G. Morabito are with the Dipartimento di Ingegneria Elettrica Elettronica e Informatica, University of Catania, Catania, Italy.}
\thanks{S. Palazzo is with CNIT CONLab, Catania, Italy.}}
\maketitle
\begin{abstract}
Timing-channel communications reduce transmission energy by conveying part of the information associated with a source update through the timing of the corresponding transmission. The resulting delay, however, may reduce the information that the update provides about the current state of the monitored process. We derive an exact finite-quantizer characterization of the mutual information and the resulting energy efficiency, explicitly accounting for source-dependent transmission delays and the discrete nature of quantized observations. The formulation applies to arbitrary deterministic scalar quantizers and timing-symbol assignments, including randomized and payload-seeded deterministic scrambling, and reduces to one-dimensional integrations for stationary Gaussian sources. We distinguish total mutual information at reception from its delay-conditioned counterpart and establish their equivalence under independent uniform XOR scrambling. An Ornstein--Uhlenbeck example compares independent uniform masks and a deterministic scrambling scheme seeded by the conventionally transmitted least significant bits, illustrating the accuracy and limitations of a tractable Gaussian approximation.
\end{abstract}
\begin{IEEEkeywords}
Timing channel, energy efficiency, information freshness, mutual information, quantization.
\end{IEEEkeywords}
\section{Introduction}
\IEEEPARstart{I}{n} wireless monitoring applications, a sensor periodically acquires samples of a physical process and communicates their quantized representations to a destination. If the sampling instants are known to the destination, some bits of a sample can be encoded in the waiting time before the packet transmission rather than being transmitted explicitly. Reducing the number of physically transmitted bits can save energy, but the additional waiting time can make the received update less informative about the current state of the process.

A characterization based on an additive Gaussian quantization-noise model leads to convenient expressions in terms of the autocorrelation function of the source. However, the quantized representation is discrete, and the transmission delay may depend on the sampled value. Neither the equiprobability of timing symbols nor a high quantizer resolution establishes the joint Gaussianity or independence required by such a model. Here, we develop a finite-resolution formulation that requires none of these approximations. The resulting expressions provide a reference against which simpler analytical models can be assessed.
\section{System model}
Let $X(t)$ be a stationary real-valued process with marginal density $f_X(x)$, and let $X_i=X(t_i)$ denote the sample taken at time $t_i$. The sampling instants are deterministic and periodic with period $T_s$. A scalar quantizer with $b$ bits has $L=2^b$ distinct reconstruction values $y_j$ and decision intervals $\mathcal A_j=[a_j,a_{j+1})$, $j=0,\ldots,L-1$, where $a_0=-\infty$ and $a_L=+\infty$. Its index and reconstruction are
\begin{equation}
 J_i=j\ \Longleftrightarrow\ X_i\in\mathcal A_j,\qquad Y_i=y_{J_i}.
\end{equation}
The index probabilities are
\begin{equation}\label{eq:p}
 p_j=\int_{a_j}^{a_{j+1}} f_X(x)\,dx.
\end{equation}
A packet contains $B=b+h$ bits, where $h$ denotes the overhead. Of the $b$ quantization bits, $n=n_{\TC}$ are conveyed through the timing channel, $0\leq n\leq b$. Define $M=2^n$. The timing symbol $K_i\in\{0,\ldots,M-1\}$ determines the delay $\tau_i=K_i\Delta$, where $\Delta>0$ is the timing resolution. For instance, transmitting the $n$ least significant bits without scrambling gives $K_i=J_i\bmod M$. More generally, let
\begin{equation}\label{eq:s}
 s_{jk}=\Prob(K_i=k\mid J_i=j),\quad \sum_k s_{jk}=1.
\end{equation}
The assignment may be deterministic or randomized. In the randomized case, we assume that the timing mechanism depends on the source only through $J_i$, with exogenous randomness independent of the source trajectory. We assume error-free timing and payload decoding, negligible transmission duration (or a known fixed duration included in the delay), and $(M-1)\Delta<T_s$ to avoid update overlap. The current source value at reconstruction is
\begin{equation}
 Z_i\equiv\widetilde X_i=X(t_i+K_i\Delta).
\end{equation}
For a constant transmission energy $E_b$ per explicitly transmitted bit, the energy per update is $(B-n)E_b$. This model isolates transmission energy; sensing, synchronization, idle listening, and scrambling overhead are not included. We require $B-n>0$ when defining energy efficiency.
\section{Exact information-theoretic characterization}
\subsection{Joint distribution at reception}
For a fixed $u>0$, denote by $f_u(z\mid x)$ the conditional density of $X(t+u)$ given $X(t)=x$. No Markov property is required. Define the joint density of the continuous observation and a quantization interval at a \emph{fixed} lag $k\Delta$ as
\begin{equation}\label{eq:c}
 c_{jk}(z)=\int_{\mathcal A_j} f_X(x) f_{k\Delta}(z\mid x)\,dx,
\end{equation}
with $c_{j0}(z)=f_X(z)\mathbf 1_{\{z\in\mathcal A_j\}}$. The assumed assignment mechanism gives the following joint density/mass at the actual reception time:
\begin{equation}\label{eq:g}
 g_{jk}(z)=s_{jk}c_{jk}(z),\quad \int g_{jk}(z)\,dz=p_js_{jk}.
\end{equation}
Indeed, conditioning on $X_i=x\in\mathcal A_j$ determines the index, and the probability of choosing $k$ is $s_{jk}$, independent of the source trajectory conditional on the index. Consequently, setting
\begin{align}
 w_k&=\sum_j p_js_{jk}, &g_k(z)&=\sum_j g_{jk}(z),\label{eq:weights}\\
 g_j(z)&=\sum_k g_{jk}(z), &g(z)&=\sum_{j,k}g_{jk}(z),\label{eq:marg}
\end{align}
we obtain the timing-symbol probabilities $w_k$ and the marginal density $g(z)$ of $Z_i$. In particular,
\begin{equation}\label{eq:selected}
 f_{X_i\mid K_i}(x\mid k)=\frac{f_X(x)}{w_k}\sum_j s_{jk}\mathbf 1_{\{x\in\mathcal A_j\}}.
\end{equation}
Thus, even when $w_k=1/M$, the conditional distribution need not equal $f_X$. Likewise, stationarity at deterministic times does not imply $g(z)=f_X(z)$ at source-dependent reception times.
\subsection{Mutual information and timing side information}
All logarithms are base two. Zero-probability terms are omitted, and integrals without limits extend over $\mathbb R$. The mutual information associated with the reconstructed value alone is
\begin{equation}\label{eq:yonly}
 I(Z_i;Y_i)=I(Z_i;J_i)=\sum_j\int g_j(z)\log_2\frac{g_j(z)}{p_jg(z)}\,dz.
\end{equation}
The receiver also observes the timing symbol. The total information about $Z_i$ in the received index and timing symbol is
\begin{equation}\label{eq:total}
 I_{\TC}=I(Z_i;J_i,K_i)=\sum_{j,k}\int g_{jk}(z)\log_2\frac{g_{jk}(z)}{p_js_{jk}g(z)}\,dz.
\end{equation}
If the performance metric is defined by averaging the information conditional on the realized delay, its exact expression is
\begin{align}\label{eq:cond}
 \overline I_{\TC}&=I(Z_i;J_i\mid K_i)\\
 &=\sum_{j,k}\int g_{jk}(z)\log_2\frac{w_kg_{jk}(z)}{p_js_{jk}g_k(z)}\,dz.\nonumber
\end{align}
This expression is equivalent to weighting $I(Z_i;J_i\mid K_i=k)$ by $w_k$, not necessarily by $1/M$. The chain rule yields
\begin{equation}\label{eq:chain}
 I_{\TC}=I(Z_i;K_i)+\overline I_{\TC},
\end{equation}
where
\begin{equation}
 I(Z_i;K_i)=\sum_k\int g_k(z)\log_2\frac{g_k(z)}{w_kg(z)}\,dz.
\end{equation}
For a deterministic assignment $k=k(j)$, $K_i$ is a function of $J_i$ and \eqref{eq:total} reduces to \eqref{eq:yonly}. Nevertheless, \eqref{eq:cond} may differ from \eqref{eq:total}, since conditioning on the timing symbol removes the information it provides. In particular, if all index bits are conveyed through timing without scrambling, $I(Z_i;J_i\mid K_i)=0$, which does not imply zero information at reception.

For randomized assignments, \eqref{eq:total} is the mutual information of the observation $(J_i,K_i)$, not necessarily of $J_i$ alone. The conditional quantity always satisfies $0\leq\overline I_{\TC}\leq H(J_i\mid K_i)\leq b$. The total quantity is bounded by $H(J_i,K_i)$ and by $b$ for deterministic assignments. The distinction is relevant because the target $Z_i$ is evaluated at a time selected by the communication mechanism.
\subsection{Uniform XOR scrambling}\label{sec:mask}
Let $A_i$ be an $n$-bit independent uniform mask, known to transmitter and receiver. The timing symbol is
\begin{equation}
 K_i=(J_i\bmod M)\oplus A_i,
\end{equation}
where $\oplus$ denotes bitwise XOR. For every $j$ and $k$, exactly one mask produces $k$, so
\begin{equation}\label{eq:uniform}
 s_{jk}=1/M,\qquad w_k=1/M.
\end{equation}
This proves independence of $K_i$ from the entire source trajectory (under the stated independent-mask assumption), not merely equiprobability. For each fixed $k$, $\sum_j c_{jk}(z)=f_X(z)$ by stationarity; hence $g_k(z)=f_X(z)/M$, $g(z)=f_X(z)$ and $I(Z_i;K_i)=0$. In this case the two quantities in \eqref{eq:chain} coincide exactly:
\begin{equation}\label{eq:avg}
 I_{\TC}=\overline I_{\TC}=\frac{1}{M}\sum_{k=0}^{M-1}\I(k\Delta),
\end{equation}
where
\begin{equation}\label{eq:fixed}
 \I(k\Delta)=\sum_j\int c_{jk}(z)\log_2\frac{c_{jk}(z)}{p_j f_X(z)}\,dz.
\end{equation}
Equation \eqref{eq:avg} measures the information of the received $(J_i,K_i)$ with the randomness averaged out. If a different metric is desired, namely the information increment relative to the receiver's prior knowledge of the actual mask, the exact quantity is $I(Z_i;J_i,K_i\mid A_i)$. It is evaluated by applying \eqref{eq:total} conditional on each mask, using the corresponding deterministic assignment and averaging over masks. In uniform XOR scrambling, $A_i$ is a function of $(J_i,K_i)$, so
\begin{equation}
 I(Z_i;J_i,K_i\mid A_i)=I_{\TC}-I(Z_i;A_i).
\end{equation}
The last term need not vanish because the reception time depends on the mask. Thus, independence obtained by averaging over the mask must not be interpreted as independence conditional on a fixed mask. We use \eqref{eq:avg} for the independent-mask numerical comparison below.
\subsection{Scrambling seeded by conventionally transmitted bits}\label{sec:seeded}
An alternative implementation requires neither a shared random mask nor a time-dependent seed. The $\ell=b-n$ least significant bits are sent conventionally, while the $n$ most significant bits are conveyed through timing. Write
\begin{equation}
 L_j=j\bmod 2^{\ell},\qquad U_j=\lfloor j/2^{\ell}\rfloor.
\end{equation}
The transmitter derives an $n$-bit pseudorandom mask $A_j=F_n(L_j)$ from the conventional bits and sets
\begin{equation}\label{eq:seeded}
 k(j)=U_j\oplus F_n(L_j),\qquad s_{jk}=\mathbf 1_{\{k=k(j)\}}.
\end{equation}
The receiver obtains $L_j$ from the packet and $k$ from the delay, regenerates $F_n(L_j)$, and recovers $U_j=k\oplus F_n(L_j)$, hence $j=2^{\ell}U_j+L_j$. No mask is transmitted. This is a deterministic bijection between $j$ and $(L_j,k)$, not a random assignment for a given $j$.

Although the least significant bits are often more variable for slowly varying signals, their use as a seed does not guarantee independent or uniformly distributed timing symbols. In particular, $H(K_i\mid X_i)=0$, so $I(X_i;K_i)=H(K_i)$ even when $w_k$ is nearly uniform. Scrambling can disperse the quantization intervals associated with each timing symbol, but cannot establish statistical independence from the exact sampled value.

The exact model in \eqref{eq:total} and \eqref{eq:cond} applies directly. Because $K_i$ is a deterministic function of $J_i$, we use $I(Z_i;J_i)$ as the total per-update information; the conditional quantity excludes the information provided by the timing symbol itself.
\subsection{Energy efficiency}
Without timing ($n=0$, $\tau_i=0$), the reconstruction is deterministic given the source. Consequently,
\begin{equation}\label{eq:H}
 I_{\NTC}=H(J_i)=-\sum_j p_j\log_2p_j\leq b.
\end{equation}
The exact energy efficiencies, in bits per joule, are
\begin{equation}\label{eq:gamma}
 \Gamma_{\NTC}=\frac{H(J_i)}{BE_b},\qquad \Gamma_{\TC}=\frac{I_{\TC}}{(B-n)E_b}.
\end{equation}
If the conditional metric is used, replace $I_{\TC}$ by $\overline I_{\TC}$ in \eqref{eq:gamma}. For $H(J_i)>0$, the normalized energy efficiency is
\begin{equation}\label{eq:gain}
 G\equiv\frac{\Gamma_{\TC}}{\Gamma_{\NTC}}=\frac{B}{B-n}\frac{I_{\TC}}{H(J_i)}.
\end{equation}
The timing channel is beneficial if and only if $I_{\TC}/H(J_i)>1-n/B$. In the deterministic or independent uniform-mask cases, $I_{\TC}\leq H(J_i)$, so the criterion states that the fractional information loss must be smaller than the fractional energy saving.
\section{Stationary Gaussian sources}
Suppose now that $X(t)$ is a zero-mean stationary Gaussian process with variance $\sigma_X^2$ and autocorrelation function $R_{XX}(u)$. Let $r_k=R_{XX}(k\Delta)/\sigma_X^2$. For $|r_k|<1$, the conditional distribution of the sampled value given the source at the fixed lag is Gaussian with mean $r_kz$ and variance $\sigma_X^2(1-r_k^2)$. Therefore, by Bayes' rule,
\begin{align}
 c_{jk}(z)&=f_X(z)q_{jk}(z),\label{eq:gaussc}\\
 q_{jk}(z)&=\Phi\!\left(\frac{a_{j+1}-r_kz}{\sigma_X\sqrt{1-r_k^2}}\right)\nonumber\\
 &\quad-\Phi\!\left(\frac{a_j-r_kz}{\sigma_X\sqrt{1-r_k^2}}\right),\label{eq:q}
\end{align}
where $\Phi$ is the standard normal cumulative distribution function. For $r_k=\pm1$, set $q_{jk}(z)=\mathbf 1_{\{r_kz\in\mathcal A_j\}}$. Also,
\begin{equation}\label{eq:pgauss}
 p_j=\Phi(a_{j+1}/\sigma_X)-\Phi(a_j/\sigma_X).
\end{equation}
Equations \eqref{eq:g}--\eqref{eq:cond} and \eqref{eq:gaussc}--\eqref{eq:pgauss} allow exact evaluation by one-dimensional numerical integration, without approximating the quantization error as additive, Gaussian, or independent of the source. For the stationary Ornstein--Uhlenbeck (OU) process, $R_{XX}(u)=\sigma_X^2 e^{-\theta |u|}$, and $r_k=e^{-\theta k\Delta}$.

In the uniform-mask case, \eqref{eq:fixed} also takes the computationally convenient form
\begin{equation}\label{eq:entropy}
 \I(k\Delta)=H(J_i)+\int f_X(z)\sum_j q_{jk}(z)\log_2 q_{jk}(z)\,dz.
\end{equation}
At zero lag, $\I(0)=H(J_i)$ exactly. For positive lag, the data-processing inequality yields $\I(k\Delta)\leq \min\{H(J_i),-\tfrac12\log_2(1-r_k^2)\}$ for $|r_k|<1$. These identities provide useful checks of numerical implementations. Direct enumeration scales with $2^b$, motivating tractable approximations at very high resolutions.
\section{Comparison with a tractable approximation}\label{sec:validation}
An analytically convenient surrogate replaces the finite quantizer by an additive independent Gaussian noise of variance $\sigma_X^2 2^{-2b}$. The normalized variance here corresponds to the Gaussian rate-distortion expression, not the exact MSE of an optimal fixed-rate scalar quantizer \cite{cover,gray}. The resulting approximation under uniform scrambling is
\begin{equation}\label{eq:approx}
 \I^{\mathrm G}(u)=-\tfrac12\log_2\!\left(1-\frac{r^2(u)}{1+2^{-2b}}\right),
\end{equation}
where $r(u)=R_{XX}(u)/\sigma_X^2$. Its average is formed as in \eqref{eq:avg}. At zero lag, the surrogate gives $\I^{\mathrm G}(0)=\tfrac12\log_2(1+2^{2b})>b$; it is therefore not an exact finite-quantizer mutual information. Its zero-lag discrepancy is exactly
\begin{equation}
 \I^{\mathrm G}(0)-H(J_i)=b-H(J_i)+\tfrac12\log_2(1+2^{-2b}).
\end{equation}
The surrogate and the exact model must be compared using their respective no-timing baselines, particularly when assessing normalized energy efficiency.
\begin{figure*}[t]
 \centering
 \includegraphics[width=0.70\textwidth]{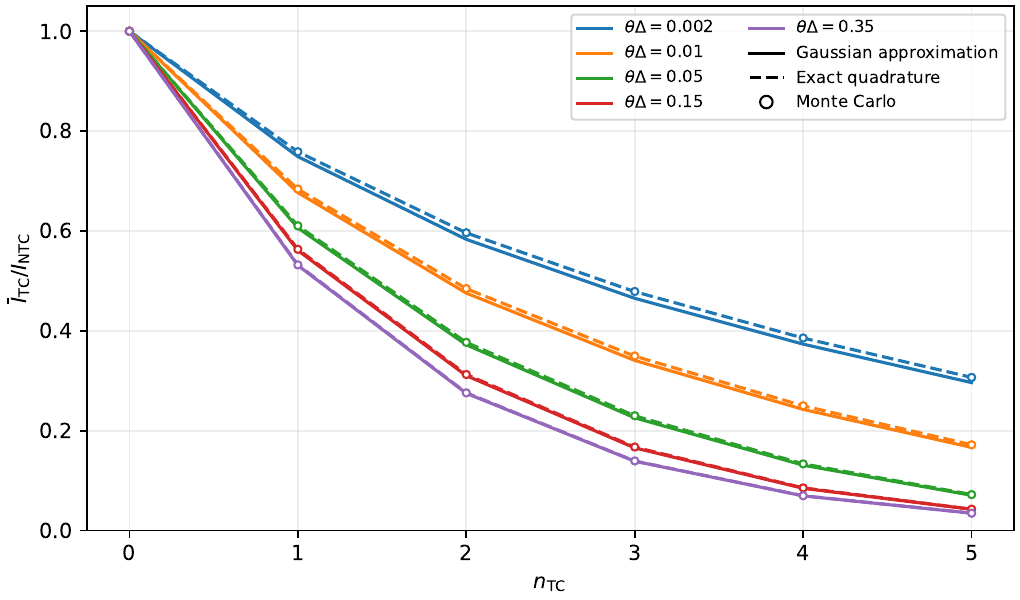}
 \caption{Normalized information retention for an 8-bit Lloyd--Max quantizer of a stationary OU source under independent uniform XOR scrambling. Solid lines: Gaussian approximation; dashed lines: exact finite-quantizer quadrature; markers: Monte Carlo estimates. Each model is normalized by its own no-timing baseline.}\label{fig:validation}
\end{figure*}
\begin{figure*}[!t]
\centering
\includegraphics[width=0.66\textwidth]{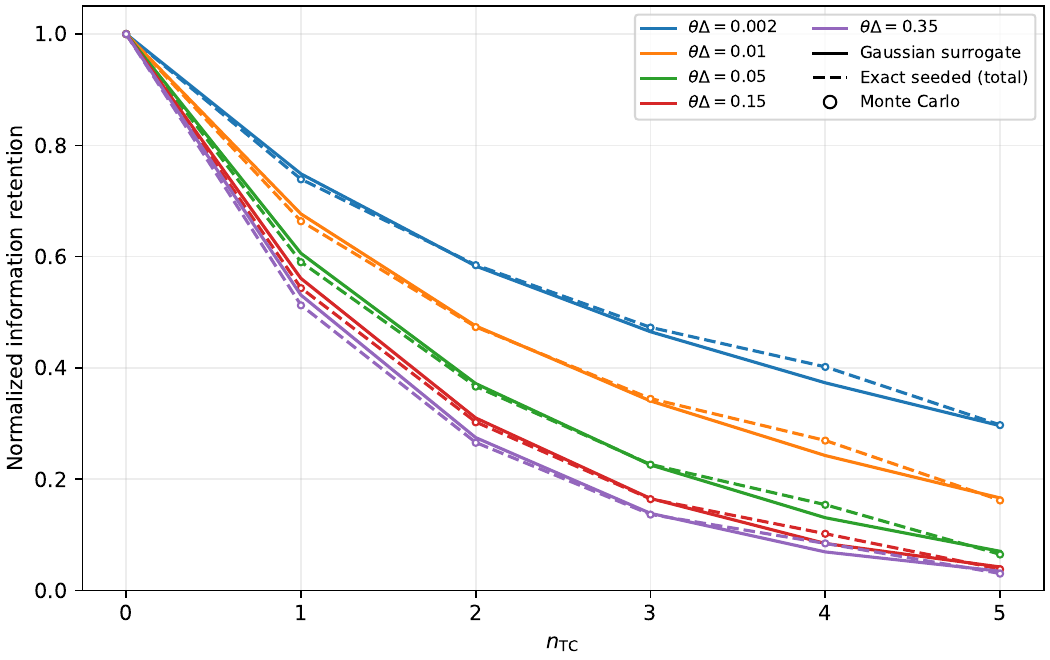}
\caption{Payload-seeded scrambling: total mutual information normalized by the no-timing baseline. Solid lines: original Gaussian surrogate; dashed lines: exact source-dependent model; circles: Monte Carlo. The surrogate is normalized by its own baseline.}\label{fig:seeded}
\end{figure*}
\begin{figure*}[!t]
\centering
\includegraphics[width=0.80\textwidth]{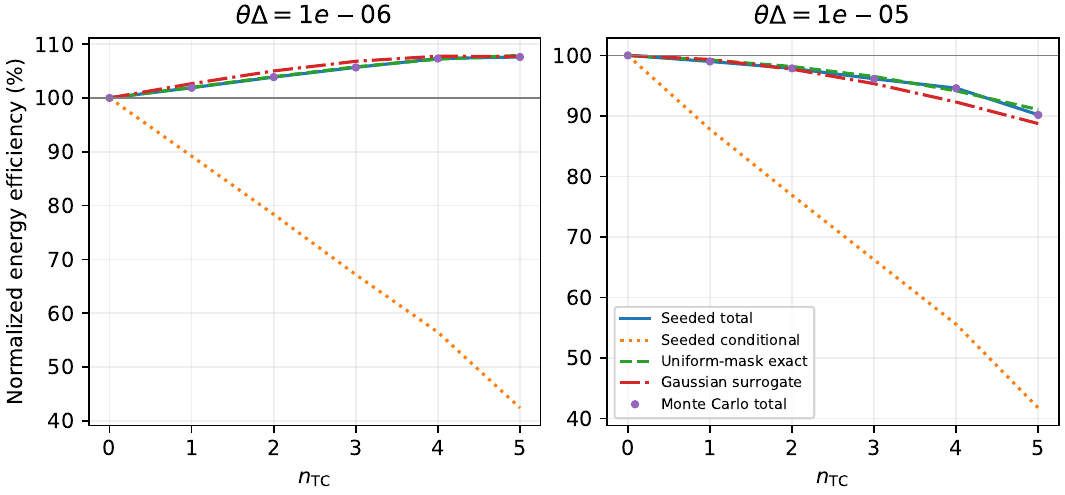}
\caption{Normalized energy efficiency ($B=32$, $b=8$) at two small normalized timing resolutions. The deterministic scheme is evaluated using both total and delay-conditioned mutual information. The uniform-mask exact model and Gaussian surrogate are reference curves.}\label{fig:seededgain}
\end{figure*}
\subsection{Numerical evaluation}
We consider a unit-variance stationary OU process and an 8-bit Gaussian Lloyd--Max quantizer \cite{lloyd,gray}, obtained by solving the centroid and midpoint conditions numerically. Its output entropy is $7.694119$ bits and its actual MSE is $4.11851\times10^{-5}$, whereas \eqref{eq:approx} gives $8.000011$ bits at zero lag. The absolute baseline discrepancy is $0.305892$ bits (3.98\% of the exact entropy).

With uniform scrambling, we evaluate \eqref{eq:entropy} using adaptive quadrature and independently estimate the same information by Monte Carlo averaging of the exact information density. For each of 30 configurations, $n\in\{0,\ldots,5\}$ and $\theta\Delta\in\{0.002,0.01,0.05,0.15,0.35\}$, we generate $10^6$ independent two-time OU realizations: $X_i\sim\mathcal N(0,1)$, $K_i$ uniform and independent, and $Z_i=e^{-\theta K_i\Delta}X_i+\sqrt{1-e^{-2\theta K_i\Delta}}\,V_i$, with independent $V_i\sim\mathcal N(0,1)$. Drawing $K_i$ uniformly is distributionally equivalent to applying independent uniform XOR masks. At positive lag the information density is $\log_2(q_{J_iK_i}(Z_i)/p_{J_i})$; at zero lag it is $-\log_2 p_{J_i}$. Common random numbers are reused across configurations, and each simulated ratio is normalized by the corresponding simulated zero-lag mean.

Figure~\ref{fig:validation} shows a maximum absolute difference of $0.01333$ (1.33 percentage points) between the exact and approximate normalized information retention. The maximum difference between the Monte Carlo and quadrature ratios is $0.000369$. For a fixed $B$ and $n$, Eq.~\eqref{eq:gain} implies that the normalized efficiency discrepancy is the retention discrepancy multiplied by $B/(B-n)$; for example, for $B=32$ and this grid it is at most 1.48 percentage points. This grid does not itself exhibit an efficiency improvement for $B\geq8$.
\begin{table}[t]
\centering
\caption{Illustrative efficiency comparison: $b=8$, $B=32$, $n=3$, uniform XOR masks.}\label{tab:gain}
\begin{tabular}{@{}lrrr@{}}
\toprule
$\theta\Delta$ & $G$ exact & $G$ approx. & $G$ Monte Carlo\\
\midrule
$10^{-6}$ & 1.05780 & 1.06807 & 1.05795\\
$10^{-5}$ & 0.96515 & 0.95327 & 0.96549\\
\bottomrule
\end{tabular}
\end{table}
To examine both sides of the efficiency-improvement boundary, Table~\ref{tab:gain} includes two additional, smaller normalized timing resolutions, with $B=32$, $b=8$ and $n=3$ (24 overhead bits). At $\theta\Delta=10^{-6}$ the exact efficiency gain is $5.78\%$, compared with $6.81\%$ under the surrogate; both predict a gain. At $10^{-5}$ both predict a loss. These are illustrative configurations rather than validation of every packet size, resolution, or real source. The chosen dimensionless lags must be compatible with the sampling constraint in a deployed system.

Finally, for the same quantizer with $n=3$ and $\theta\Delta=0.002$, but \emph{without} scrambling, numerical integration of \eqref{eq:total} and \eqref{eq:cond} gives $I_{\TC}=3.61392$ and $\overline I_{\TC}=3.29992$ bits, respectively. Their difference, $0.31401$ bits, is the information associated with the timing symbol. In this example the timing probabilities are between $0.1249925$ and $0.1250057$, nearly equiprobable, yet the timing symbol is source-dependent. This illustrates why equiprobability alone cannot justify uniform-source conditional moments or identify the two metrics.
\subsection{Validation of payload-seeded scrambling}
We now evaluate the deterministic implementation of Sec.~\ref{sec:seeded} using the same 8-bit Lloyd--Max quantizer. To specify a reproducible mask without introducing shared randomness, $F_n(L_j)$ is defined as the $n$ least significant bits of the SHA-256 digest of the one-byte unsigned representation of $L_j$. This choice is illustrative; the results are specific to this mapping. We evaluate all six values of $n$ and the five timing resolutions of Fig.~\ref{fig:validation}, as well as $\theta\Delta\in\{10^{-6},10^{-5}\}$, for a total of 42 configurations.

Each Monte Carlo experiment draws $10^6$ independent Gaussian samples and innovations as before, but computes $K_i=k(J_i)$ according to \eqref{eq:seeded}. The exact total and delay-conditioned information densities are obtained from \eqref{eq:total} and \eqref{eq:cond}. For efficiency, in the Monte Carlo calculation the smooth positive-lag marginal sums are linearly interpolated on a dense grid, while the zero-lag indicator is evaluated exactly. A direct evaluation on 1000 draws per nonzero-$n$ configuration gives a maximum absolute mean log-interpolation discrepancy of $1.18\times10^{-5}$ bits. Adaptive quadrature independently evaluates the exact expressions with integration split at the quantizer thresholds.
Figure~\ref{fig:seeded} shows that the maximum discrepancy between the Gaussian surrogate and the exact \emph{total} normalized information is 2.87 percentage points across the 42 configurations. For $B=32$, the maximum normalized energy-efficiency discrepancy is 3.28 percentage points. The maximum differences between Monte Carlo and quadrature for normalized total and conditional information are 0.062 and 0.054 percentage points, respectively.

In the original 30-configuration grid, the maximum difference between exact deterministic and exact independent-mask total retention is 2.07 percentage points. These results validate the surrogate for the total-information metric in the tested region, not the conditional metric. In fact, the maximum discrepancy between the surrogate and the exact conditional retention over the full grid is 55.07 percentage points.
\begin{table}[t]
\centering
\caption{Payload-seeded timing statistics ($b=8$). TV denotes total variation from uniform.}\label{tab:seedstats}
\begin{tabular}{@{}rrrr@{}}\toprule
$n$ & $H(K_i)$ [bits] & TV & $I(Z_i;K_i)$ [bits]$^*$\\\midrule
1 & 0.99992 & 0.00515 & 0.94729\\
2 & 1.99861 & 0.02091 & 1.83959\\
3 & 2.99675 & 0.03143 & 2.68439\\
4 & 3.89014 & 0.19155 & 3.42290\\
5 & 4.93940 & 0.12750 & 4.23247\\\bottomrule
\multicolumn{4}{l}{$^*\theta\Delta=10^{-6}$.}\\
\end{tabular}
\end{table}
Table~\ref{tab:seedstats} highlights the nonuniformity and dependence of the timing symbol; even when its entropy is close to $n$, conditioning on it removes a significant amount of information at small delays. In Fig.~\ref{fig:seededgain}, the total-information metric gives a maximum gain of 7.61\% for the deterministic scheme at $n=5$, $\theta\Delta=10^{-6}$, compared with 7.90\% under the independent-mask exact model. For the same resolution, the Gaussian surrogate attains its maximum gain of 7.76\% at $n=4$. Thus the qualitative gain prediction agrees across all 42 tested configurations, although the optimum need not coincide. At $n=3$ and $\theta\Delta=10^{-6}$ the deterministic exact gain is 5.67\%, versus 6.81\% for the surrogate; at $10^{-5}$ both predict a loss.

The delay-conditioned metric does not capture the total information in the deterministic scheme. The Gaussian approximation should therefore be interpreted as a surrogate for the \emph{total} information, not an exact conditional average for this mapping.

These experiments do not establish universal accuracy for other seeds, real traces, or larger quantizer resolutions; nor do independent OU pairs measure temporal bit-flip statistics. The energy model excludes computation of the scrambling mask.

\section{Conclusions}
We have derived an exact finite-quantizer characterization of information and energy efficiency in timing-channel communications, allowing source-dependent timing and arbitrary index-based randomized assignments. For Gaussian sources, the formulation requires only one-dimensional integrations and provides a rigorous reference for evaluating more tractable approximations.

Uniform independent XOR scrambling establishes the independence required for delay averaging exactly. In contrast, deterministic payload-seeded scrambling requires the source-dependent formulation; total and delay-conditioned information must be distinguished. The finite-quantizer mutual information must be computed using the quantizer probabilities. Numerical examples indicate close agreement of normalized information retention for the tested configurations, while highlighting the absolute baseline error, the distinction between conditional and total information, and the need to assess the approximation within the operating region of interest.
\balance


\begin{thebibliography}{3}
\bibitem{cover} T. M. Cover and J. A. Thomas, \emph{Elements of Information Theory}, 2nd ed. Wiley, 2006.
\bibitem{gray} R. M. Gray and D. L. Neuhoff, ``Quantization,'' \emph{IEEE Trans. Inf. Theory}, vol. 44, no. 6, pp. 2325--2383, Oct. 1998, doi: 10.1109/18.720541.
\bibitem{lloyd} S. P. Lloyd, ``Least squares quantization in PCM,'' \emph{IEEE Trans. Inf. Theory}, vol. 28, no. 2, pp. 129--137, Mar. 1982, doi: 10.1109/TIT.1982.1056489.
\end{thebibliography}
\end{document}